\documentclass[11pt]{article}

\usepackage[letterpaper,margin=1in]{geometry}
\usepackage{amsmath,amssymb,amsthm,mathtools}
\usepackage{microtype}
\usepackage[hidelinks]{hyperref}

\newtheorem{theorem}{Theorem}[section]
\newtheorem{lemma}[theorem]{Lemma}
\newtheorem{proposition}[theorem]{Proposition}
\newtheorem{corollary}[theorem]{Corollary}
\newtheorem{definition}[theorem]{Definition}

\newcommand{\R}{\mathbb{R}}
\newcommand{\E}{\mathbb{E}}
\newcommand{\Prb}{\mathbb{P}}
\newcommand{\cT}{\mathcal{T}}
\newcommand{\cS}{\mathcal{S}}
\newcommand{\Bell}{\mathcal{B}}
\newcommand{\OPT}{\mathsf{OPT}}
\newcommand{\cost}{\operatorname{cost}}
\newcommand{\ord}{\operatorname{ord}}
\newcommand{\one}{\mathbf{1}}
\newcommand{\norm}[1]{\left\lVert #1\right\rVert}
\newcommand{\given}{\,\middle|\,}

\newif\ifnotsubmission
\notsubmissionfalse

\title{Non-Integral $\ell_p$-Shortest Path}
\author{Charlie Anne Carlson\\University at Buffalo\\\texttt{cc387@buffalo.edu}
\and Yury Makarychev\thanks{Supported in part by NSF award EECS-2216899.}\\TTIC\\\texttt{yury@ttic.edu}
\and Ron Mosenzon\thanks{Supported in part by NSF award CCF-2402283.}\\TTIC\\\texttt{ron.mosenzon@ttic.edu}}
\date{}

\begin{document}
\maketitle

\begin{abstract}
In the $\ell_p$-Shortest Path problem, we are given a directed graph
$G=(V,E)$ with two terminals $s$ and $t$.  Every edge
$e\in E$ has a nonnegative vector cost $c(e)\in\R_{\geq0}^{\ell}$, and
the goal is to find an $s$--$t$ path $P$ minimizing
$\left\lVert\sum_{e\in P}c(e)\right\rVert_p$.

For every real $p > 1$, we give a quasipolynomial-time $\alpha$-approximation algorithm with $\alpha = O((\log n)^{1/p})$ for $1<p<2$ and
$\alpha = O(p(\log n)^{1-1/p})$ for $2\leq p<\infty$.  To obtain this result, we first design an algorithm for series-parallel graphs and then reduce the general case to the series-parallel setting. Our algorithm for 
series-parallel graphs runs in polynomial time
and achieves approximation factors $O((k+1)^{1/p})$ and
$O(p(k+1)^{1-1/p})$, respectively, where $k$ is the order of the input series-parallel graph.  For integer $p\geq2$, the same algorithm recovers the approximation guarantee of
Makarychev, Ovsiankin, and Tani (2024), later
shown to be optimal by Carlson, Makarychev, and Mosenzon (2026).

In contrast to the algorithm of Makarychev, Ovsiankin, and Tani, which uses a degree-$2p$ Sum-of-Squares relaxation and runs in time $|E|^{O(p)}$, our algorithm is based on a convex relaxation of size polynomial in the input size and novel log-convexity constraints.

We also extend the hardness results of Carlson, Makarychev, and Mosenzon to all real $p>2$: we show that our approximation guarantee for series-parallel graphs is optimal up to a constant factor when $k\geq 2\log^*p$ and the guarantee for arbitrary graphs is optimal up to an $O((\log\log n)^{2-2/p})$ factor.
\end{abstract}

\section{Introduction}
In this paper, we study a vector-cost generalization of the classical shortest path problem, in which each edge has a vector of costs and the goal is to find a path whose total cost vector has small $\ell_p$ norm.

\begin{definition}
Let $G=(V,E)$ be a directed graph with two terminals $s$
and $t$.  Assume that every edge $e\in E$ has a nonnegative cost vector $c(e)\in\R_{\geq0}^{\ell}$. Let $p\in [1,\infty]$.
For an $s$--$t$
path $P$, define
\[
 \cost(P)=\sum_{e\in P}c(e)
 \qquad\text{and}\qquad
 \cost_{\ell_p}(P)=\norm{\cost(P)}_p.
\]
In the $\ell_p$-Shortest Path problem, the goal is to find an $s$--$t$ path $P$ minimizing $\cost_{\ell_p}(P)$.  We write $\OPT_p$ for the
optimum value of the problem.
As is standard, we will denote the number of vertices and edges in the graph by $n$ and $m$, respectively.
\end{definition}
A coordinate of the cost vector may represent a cost for one party,
a cost under one possible scenario, or the consumption of one resource.
Thus, the same abstraction captures fair routing, robust optimization,
and resource-aware planning.
The parameter $p$ determines how strongly the objective favors a
balanced cost vector: for $p=1$, it measures the total cost; as $p$
increases, large coordinates receive more weight; and for $p=\infty$,
the cost is simply the largest coordinate of $\cost(P)$.

When $p=1$, or when $\ell=1$, ordinary shortest path solves the problem
exactly.  The case $p=\infty$ was introduced as \emph{Robust Shortest
Path} by Yu and Yang~\cite{YuYang98} and has received the most
attention~\cite{ABV,KZ09,KZ25,LXZ}.  Kasperski and Zieli\'nski~\cite{KZ25} gave an
$O\bigl(\sqrt{n\log\ell/\log\log\ell}\bigr)$-approximation algorithm for
$p=\infty$ in polynomial time; this remains the best known approximation
algorithm for general instances running in true polynomial time.  There
has been more progress with quasipolynomial-time algorithms.  Li, Xu,
and Zhang~\cite{LXZ} gave an $O(\log n\log\ell)$-approximation for
$p=\infty$ in quasipolynomial time.  For finite integer $p>1$,
Makarychev, Ovsiankin, and Tani~\cite{MOT} gave an
$O\bigl(p(\log n/\log\log n)^{1-1/p}\bigr)$-approximation in
quasipolynomial time using Sum-of-Squares (SoS), together with stronger
guarantees on series-parallel graphs.

On the hardness side, Kasperski and Zieli\'nski~\cite{KZ09} proved
that $p=\infty$ is $\Omega(\log^{1-\eta}n)$-hard to approximate for
every constant $\eta>0$, assuming
$\mathrm{NP}\nsubseteq\mathrm{ZPTIME}(n^{\operatorname{polylog}n})$.
Makarychev, Ovsiankin, and Tani~\cite{MOT} improved this to
$\Omega(\log n/\log\log n)$ under the same assumption, and Carlson,
Makarychev, and Mosenzon~\cite{CMM} to $\Omega(\log^2n/\log^4\log n)$
under a stronger one.  For finite integer $p\geq2$, Carlson,
Makarychev, and Mosenzon~\cite{CMM} established nearly matching
hardness: they proved that
$\Omega\bigl(p(\log n/\log^2\log n)^{1-1/p}\bigr)$-approximation is
hard even for quasipolynomial-time algorithms, as well as essentially
matching hardness on series-parallel graphs.  Both the algorithmic
results of~\cite{MOT} and the hardness results of~\cite{CMM} rely
crucially on $p$ being an integer, and neither argument has a direct
fractional analogue.

\subsection{Our results}\label{sec:results}
Our main result removes the integrality restriction on $p$.  On
series-parallel graphs, we give a polynomial-time approximation
algorithm for every $p>1$ and an asymptotically matching hardness bound
for every fixed non-integral $p>2$.  For integer $p$, the same algorithm
recovers the guarantee of Makarychev, Ovsiankin, and Tani~\cite{MOT}
using a much smaller convex program.  Through a standard reduction, the
series-parallel algorithm also gives a quasipolynomial-time algorithm
for arbitrary graphs.

A series-parallel decomposition builds a graph from edges by repeated
series and parallel composition.  Following Makarychev, Ovsiankin, and
Tani~\cite{MOT} and Carlson, Makarychev, and Mosenzon~\cite{CMM}, we
measure the complexity of a supplied decomposition by its \emph{order}.
An edge has order zero, a parallel composition has the maximum order of
its children, and a series composition has one plus the maximum order of
its children.  The order of the decomposition is the order of its root
block.  Thus a parallel family of edges has order zero.  The supplied
decomposition is part of the input, and we say that a series-parallel
graph has order $k$ when it is supplied with a decomposition of order
$k$.  We write $\cT$ for the set of all blocks of the decomposition;
Section~\ref{sec:prelim} gives the formal definitions.

Our exact bounds use the higher-order Bell numbers $\Bell_h(q)$. We provide a review of Bell numbers in Section~\ref{sec:bell-numbers}.
For interpreting the results, it is enough to know that
\[
 \Bell_h(q)^{1/q}=\Theta\bigl(qh^{1-1/q}\bigr)
 \qquad\text{when }q\geq2\text{ and }h\geq2\log^*q.
\]
Makarychev, Ovsiankin, and Tani proved the upper bound, and Carlson,
Makarychev, and Mosenzon proved the matching lower
bound~\cite{MOT,CMM}.

The finite exponents naturally divide into three regimes.  For
$1<p<2$, it suffices to control the expected cost of each block, and
our convex program needs no constraints on higher moments.  For integer
$p\geq2$, expanding the $p$-th power of the cost as a polynomial leads
to the higher-order Bell-number factor.  For non-integral $p>2$, we
combine the two integer moments adjacent to $p$; this gives the same
asymptotic dependence on $p$ and the decomposition order, although the
exact expression is different.

To state the exact guarantee for non-integral $p>2$, define
\begin{equation}\label{eq:def-D}
 r=\lfloor p\rfloor,
 \qquad
 \delta=p-r,
 \qquad
 D_h(p)=\Bell_h(r-1)^{1-\delta}\Bell_h(r)^\delta.
\end{equation}
Define also
\begin{equation}\label{eq:def-K}
 K_p=
 \begin{cases}
  2^{p-1}-1,&p\in[1,2]\cup[3,\infty),\\
  p,&p\in(2,3).
 \end{cases}
\end{equation}
All approximation guarantees below concern the expected cost of the
returned path.

\begin{theorem}[Main theorem]\label{thm:main}
Let $G$ be a directed series-parallel graph supplied with a
decomposition of order $k$.  For every non-integral $p>1$ and every
$\varepsilon>0$, there is a randomized algorithm, with running time
polynomial in the encoded instance size, $\lceil p\rceil$, and
$1/\varepsilon$, that returns a path $P$ with the following guarantees.
\begin{enumerate}
 \item If $1<p<2$, then
 \[
  \E\cost_{\ell_p}(P)
  \leq(1+\varepsilon)(k+1)^{1/p}\OPT_p.
 \]
 \item If $p>2$, then
 \[
  \E\cost_{\ell_p}(P)
  \leq(1+\varepsilon)
  \left(1+K_p\sum_{h=1}^{k}D_h(p)\right)^{1/p}\OPT_p.
 \]
 In particular, the expected approximation factor is
 $O(p(k+1)^{1-1/p})$.
\end{enumerate}
\end{theorem}

For integer $p$, the same convex relaxation gives the Bell-number
factor of Makarychev, Ovsiankin, and Tani~\cite{MOT}.

\begin{theorem}[Integer $p$]\label{thm:integer}
Let $G$ be a directed series-parallel graph supplied with a
decomposition of order $k$.  For every integer $p\geq1$ and every
$\varepsilon>0$, there is a randomized algorithm, with running time
polynomial in the encoded instance size, $p$, and $1/\varepsilon$, that
returns a path $P$ satisfying
\[
 \E\cost_{\ell_p}(P)
 \leq(1+\varepsilon)\Bell_k(p)^{1/p}\OPT_p.
\]
\end{theorem}

This is the guarantee of Makarychev, Ovsiankin, and Tani~\cite{MOT},
later shown to be optimal by Carlson, Makarychev, and
Mosenzon~\cite{CMM}.  Their algorithm solves a degree-$2p$
SoS relaxation with $m^{O(p)}$ variables and runs in
time $m^{O(p)}\varepsilon^{-O(1)}$.  Ours solves a convex program with
$O(\ell\,|\cT|\lceil p\rceil)$ variables and constraints, so its
running-time exponent does not depend on $p$.  Thus the new formulation
is not merely a fractional extension of the earlier algorithm: it is a
new relaxation that recovers their guarantee without using SoS.  We
compare the two techniques in
Section~\ref{sec:relation-to-previous-work}.
We note that when $p$ is constant, both approaches run in polynomial time.

A standard black-box reduction replaces an arbitrary $n$-vertex graph
by a quasipolynomial-size series-parallel graph whose decomposition has
order $O(\log n)$.  Applying our series-parallel algorithm inside this
reduction gives the following.

\begin{corollary}[Arbitrary directed graphs]\label{cor:general-graph}
Let $G$ be a directed graph on $n\geq2$ vertices.  For every $p>1$ and
every $\varepsilon>0$, there is a randomized algorithm for
$\ell_p$-Shortest Path whose running time is $n^{O(\log n)}$ times a
polynomial in the input size and $1/\varepsilon$, and whose expected
approximation factor is
\[
 \begin{cases}
  O((\log n)^{1/p}),&1<p<2,\\
  O(p(\log n)^{1-1/p}),&p\geq2.
 \end{cases}
\]
\end{corollary}

We complement these algorithms with asymptotically matching hardness
results for non-integral $p>2$, first on series-parallel graphs and
then on arbitrary graphs.

\begin{theorem}[Hardness on series-parallel graphs]\label{thm:hardness-sp}
Fix a non-integral $p>2$, let $r=\lfloor p\rfloor$, and put
\[
 \theta_{p,r}=\frac{p-1}{p(r-1)}.
\]
For every fixed integer $k\geq1$ and every $\varepsilon>0$, it is NP-hard
to approximate $\ell_p$-Shortest Path on series-parallel graphs of order
$k$ within a factor
\[
 \Bell_k(r)^{\theta_{p,r}}-\varepsilon.
\]
\end{theorem}

For fixed $p$ and large $k$, this factor is $\Theta_p(k^{1-1/p})$, so
for every fixed non-integral $p>2$ the upper and lower bounds agree up to
a constant depending on $p$.  When $k\geq2\log^*p$, the factor is
$\Omega(p(k+1)^{1-1/p})$ with an absolute constant, so the two bounds
agree up to a universal constant.  Together with
Theorem~\ref{thm:integer} and the hardness result of Carlson,
Makarychev, and Mosenzon~\cite{CMM} for integer $p$, this shows that for
every $p\geq2$, integral or not, the optimal approximation factor on
series-parallel graphs of order $k\geq2\log^*p$ is
$\Theta(p(k+1)^{1-1/p})$.

For arbitrary graphs, we prove the following.

\begin{corollary}[Hardness on arbitrary graphs]\label{cor:hardness-general}
Assume
\[
 \mathrm{NP}\not\subseteq
 \bigcap_{\delta>0}\mathrm{DTIME}(2^{n^\delta}).
\]
There is a constant $c>0$ such that, for every fixed non-integral $p>2$,
no deterministic polynomial-time algorithm has approximation ratio at
most
\[
 c p\left(\frac{\log n}{\log^2\log n}\right)^{1-1/p}
\]
for all sufficiently large $n$ on arbitrary directed graphs.
Here $n$ is the number of graph vertices.
\end{corollary}

The gap between this bound and Corollary~\ref{cor:general-graph} is
$O((\log\log n)^{2-2/p})$.  These statements concern different
running-time regimes: the upper bound is achieved in quasipolynomial
time, whereas the lower bound rules out deterministic polynomial-time
algorithms.

\subsection{Comparison of techniques}%
\label{sec:relation-to-previous-work}
At a technical level, the SoS relaxation of Makarychev, Ovsiankin, and
Tani contains a variable for every edge, representing the probability
that the path uses that edge, together with variables for products of
small collections of edge variables.  The rounding itself uses only the
edge variables: they form a unit $s$--$t$ flow and define a random walk
that chooses each outgoing edge with probability proportional to its
variable.  The product variables enter only the analysis, where they
are used to bound the moments of the cost of the random walk.  Our
relaxation produces the same kind of edge variables and therefore
supports the same random walk.

The difference lies in how the moment inequalities used to analyze that
walk are obtained.  Instead of variables for products of edges, we keep
scalar variables for the successive moments of the cost in every
decomposition block and cost coordinate, and impose the inequalities
$w_q^2\leq w_{q-1}w_{q+1}$ between consecutive moments directly on those
variables.  Every sequence of actual moments satisfies these
inequalities, and they are exactly what the analysis needs to bound a
product of low-order moments by a single moment of higher order, which
is the step the earlier analysis derived from SoS.  The resulting
program has $O(\ell|\cT|\lceil p\rceil)$ variables and constraints and
can be optimized with a running-time exponent independent of $p$,
whereas the degree-$2p$ SoS formulation has $m^{O(p)}$ variables and its
algorithm runs in time $m^{O(p)}\varepsilon^{-O(1)}$.  For $1<p<2$,
only first-moment variables are needed and no moment inequalities are
imposed.  To the best of our knowledge, this is the first approximation
algorithm whose relaxation imposes inequalities between successive
moments directly, in place of the product variables of an SoS
relaxation.

The strengthening beyond the usual flow relaxation is essential.  The
natural relaxation that minimizes
$\lVert\sum_e x_ec(e)\rVert_p$ over unit $s$--$t$ flows has integrality
gap $\ell^{1-1/p}$ even on $\ell$ parallel edges: give the $j$-th edge
cost equal to the $j$-th unit vector.  Every path has cost one, while
the uniform flow has value $\ell^{1/p-1}$.  This factor is also trivial
to attain, by running ordinary shortest path with the scalar edge costs
$\lVert c(e)\rVert_1$.

Our hardness proof uses the construction of Carlson, Makarychev, and
Mosenzon~\cite{CMM} for integer exponents as a black box.  We observe
that in their construction every $s$--$t$ path has the same
$\ell_1$-cost, and we add an interpolation argument between the
$\ell_1$, $\ell_r$, and $\ell_p$ norms to pass from their soundness
guarantee at the integer $r=\lfloor p\rfloor$ to non-integral $p$.  We
describe this below.

Finally, the arbitrary-to-series-parallel reduction appeared implicitly
in Li, Xu, and Zhang~\cite{LXZ} and was subsequently used by Makarychev,
Ovsiankin, and Tani~\cite{MOT}.  We use this existing reduction
unchanged, placing our new series-parallel algorithm inside it.

\subsection{Overview of the algorithms and proofs}

The algorithmic proof has two parts: the series-parallel algorithm,
which is the technical core, and the reduction to the series-parallel
case.  The reduction transforms any $n$-vertex graph into a
series-parallel graph of size $n^{O(\log n)}$ whose $s$--$t$ paths
correspond to $s$--$t$ walks of at most $n$ edges in the original graph,
with the same cost.  Since costs are nonnegative, removing cycles from a
walk does not increase its cost, so the two instances have the same
optimum.  This reduction is standard, and we present it in
Appendix~\ref{sec:general-reduction} for completeness.

Now fix a series-parallel graph with a decomposition of order $k$.  Set
$Q=p$ when $p$ is integral, and $Q=\lfloor p\rfloor$ otherwise.  For
every block $B$, the convex program has a variable $p_B$ representing
the probability that the rounded path visits $B$.  For every coordinate
$i$ and integer $q\in[Q]$, it also has a variable $w_{B,i,q}$ whose
intended value is
\[
 \E\!\left[C_i(P,B)^q\right],
\]
where $C_i(P,B)$ denotes the $i$-th coordinate of the cost vector
$C(P,B)=\sum_{e\in P\cap E(B)}c(e)$.  The program has three kinds of
constraints.  First, the variables $p_B$ satisfy the relations that
visitation probabilities must satisfy: $p_G=1$, every child of a series
block has the same $p$-value as the block, and the $p$-values of the
children of a parallel block sum to that of the block.  In particular,
the edge variables $(p_e)_{e\in E}$ form a unit $s$--$t$ flow.  Second,
the moment variables are tied to the graph: at a leaf $e$, the variable
equals $p_e\,c_i(e)^q$, and at an internal block it is at least the sum
of the children's variables.  This is an equality for parallel blocks and
an inequality for series blocks, since $(\sum_j a_j)^q\geq\sum_j a_j^q$
for nonnegative $a_j$.  Third, the program contains constraints of the
form
\[
 w_{B,i,q}^2\leq w_{B,i,q-1}w_{B,i,q+1}
 \qquad(1\leq q<Q),
\]
which every sequence of actual moments satisfies; we refer to them as
log-convexity constraints.  The program does not require these
variables to be the moments of a common distribution; it retains only
the numerical relations used in the analysis.  Each log-convexity
constraint defines a convex set, so the feasible region is convex.  The
program has $O(\ell\cdot |\cT|\cdot Q)$ variables and constraints.

Rounding uses only the edge variables $(p_e)_{e\in E}$.  At each reached
vertex, it chooses an outgoing edge with probability proportional to
$p_e$.  The same distribution has a recursive description: a parallel
block chooses one child according to its share of the flow, while a
series block independently rounds all of its children and concatenates
their paths.  The independence at series blocks permits an induction on
integer moments.  If $B$ has order $h$ and $p_B>0$, then for every
integer $q\leq Q$,
\[
 \E[C_i(B)^q\mid P\text{ visits }B]
 \leq \Bell_h(q)\frac{w_{B,i,q}}{p_B}.
\]
Expanding the $q$-th power at a series block groups terms according to a
partition of the $q$ factors.  The recurrence defining $\Bell_h$
accounts for these partitions, while the log-convexity constraints
combine the resulting product of moment variables into one variable of
the total order.  For integer $p$, minimizing the sum over coordinates
of the $p$-th moment variables of the root block and applying this bound
gives Theorem~\ref{thm:integer}.

For non-integral $p$, there is no finite expansion of the $p$-th power.
We instead prove a fractional-moment inequality that separates the
$p$-th moment of a sum of independent variables into its individual
$p$-th moments and one interaction term.  When $1<p<2$, the interaction
is controlled by the first moment.  When $p=r+\delta>2$, it is
controlled by
\[
 K_p M(r-1)^{1-\delta}M(r)^\delta M(1),
\]
where $M(q)$ is the $q$-th moment of the sum.  The integer-moment bound
controls these three moments, and weighted AM--GM converts their product
into a sum of convex functions of the moment variables.  Adding the
corresponding local penalty at every series block gives an objective
that dominates the expected $p$-th power of the rounded cost.  A
charging argument based on the order of the visited blocks bounds this
objective on an optimal path by the factors in Theorem~\ref{thm:main}.
Approximate convex optimization, the random-walk rounding, and Jensen's
inequality complete the algorithm.

For hardness, we use the construction of Carlson, Makarychev, and
Mosenzon~\cite{CMM} for $r=\lfloor p\rfloor$.  After rescaling, every
path cost $x_P$ in their instance has $\lVert x_P\rVert_1=1$; when the
instance is satisfiable there is a path with $x_{P^*}=D^{-1}\one$, and
when it is not, every path has
$\lVert x_P\rVert_r^r\geq(1-\eta)\Bell_k(r)D^{1-r}$, where $D$ is the
dimension.  Interpolating $\lVert\cdot\rVert_r$ between
$\lVert\cdot\rVert_1$ and $\lVert\cdot\rVert_p$ gives
\[
 \lVert x_P\rVert_p
 \geq\bigl((1-\eta)\Bell_k(r)\bigr)^{\theta_{p,r}}D^{1/p-1}
\]
in the second case, while in the first case
$\lVert x_{P^*}\rVert_p=D^{1/p-1}$.  Comparing the two proves
Theorem~\ref{thm:hardness-sp}; tracking the size of the construction as
$k$ grows yields Corollary~\ref{cor:hardness-general}.

\subsection{Organization}

Section~\ref{sec:prelim} records the facts about series-parallel
decompositions, higher-order Bell numbers, log-convex sequences, and
perspectives used in the proofs.  Section~\ref{sec:relaxation-rounding}
defines the convex program, analyzes the rounding, and proves
Theorem~\ref{thm:integer}.  Section~\ref{sec:nonintegral} proves the
fractional-moment inequalities, constructs and analyzes the objectives
for non-integral $p$, and proves Theorem~\ref{thm:main}; the details of
solving the convex program to the required accuracy are deferred to
Appendix~\ref{app:optimization}.
Section~\ref{sec:hardness} proves the hardness results,
Theorem~\ref{thm:hardness-sp} and Corollary~\ref{cor:hardness-general}.
Corollary~\ref{cor:general-graph} follows from a standard reduction to
series-parallel graphs, which we give in
Appendix~\ref{sec:general-reduction}.

\section{Preliminaries}\label{sec:prelim}

In this section, we specify the graph model and collect the facts about
series-parallel decompositions, Bell numbers, log-convex sequences, and
perspectives used later.

Our series-parallel decompositions and constructions may use parallel
edges.  When a simple graph representation is desired, subdivide every
edge in a parallel family through a distinct private vertex, put its
original cost on the first new edge, and give the second new edge cost
zero.  This preserves all terminal-path costs and increases the graph
size only linearly in the number of edges.  Replacing each leaf in a
supplied decomposition in this way increases its order by at most one.
Thus this conversion preserves the asymptotic order bounds, while exact
order-sensitive statements below refer to the supplied decomposition
before any such conversion.

We assume that the terminals are distinct and that an
$s$--$t$ path exists; otherwise infeasibility can be detected separately.
For a positive integer $d$, we write $[d]=\{1,\ldots,d\}$.  We use
base-two logarithms throughout.  We use $\log^*x$ for the least number of
times one must apply the base-two logarithm to $x$ to obtain a value at
most one.

\subsection{Series-parallel decompositions}

A \emph{block} is a finite directed two-terminal multigraph with distinct
designated source $s_B$ and sink $t_B$.  A \emph{terminal path} in $B$
is an $s_B$--$t_B$ path.  A supplied decomposition tree is formed by the
following operations, which make precise the notion of order from
Section~\ref{sec:results}.  Before the stated terminal identifications,
the child blocks are taken to be disjoint.
\begin{itemize}
 \item A leaf is a single directed edge from $s_B$ to $t_B$ and has order
 zero.
 \item A parallel block is the parallel composition of one or more
 children: all child sources are identified, as are all child sinks.  Its
 order is the maximum order of its children.
 \item A series block is the series composition of two or more children
 in a fixed order: the sink of each child is identified with the source
 of the next child.  Its order is one plus the maximum order of its
 children.
\end{itemize}
The root block is $G$.  As in the introduction, we write $\cT$ for the
nodes of the supplied decomposition tree, viewed as blocks, and $\cS$
for its series blocks.

A path \emph{visits} $B$ if its restriction to $B$ is nonempty.  The
following elementary structural fact will be used throughout.

\begin{lemma}[Path restriction to a block]\label{lem:block-path-restriction}
Let $P$ be a terminal path in the root block $G$, and let $B\in\cT$.
Then either $P\cap E(B)=\varnothing$, or $P\cap E(B)$ is a terminal
path in $B$.  Consequently, if $P$ visits a parallel block, it visits
exactly one child, while if it visits a series block, it visits every
child.
\end{lemma}

\begin{proof}
This follows by induction through the supplied decomposition.  A terminal
path in a parallel block lies in one child, whereas a terminal path in a
series block is the concatenation, in order, of terminal paths through
all of its children.  Applying the same observation recursively to the
visited child blocks proves the claim.
\end{proof}

The same induction shows that every block is acyclic.

Write $E(B)$ for the edge set of $B$.  For a scalar nonnegative edge cost
$a$, let
\[
 P_B=P\cap E(B),
 \qquad
 C_a(P,B)=\sum_{e\in P_B}a(e).
\]
For coordinate $i$, write $C_i(P,B)=C_{c_i}(P,B)$.  When $P$ is the
random path produced by our rounding procedure, we abbreviate
$C_i(P,B)$ as $C_i(B)$.

\subsection{Higher-order Bell numbers}\label{sec:bell-numbers}

For $h\geq1$ and $q\geq1$, the order-$h$ Bell number $\Bell_h(q)$ is the number of rooted trees with $h+2$ levels and $q$ distinctly labeled leaves, where the root is at level $0$ and all leaves are at level $h+1$. We set $\Bell_0(q)=1$ for every integer $q\geq0$, and $\Bell_h(0)=1$.  It is immediate from this definition that $\Bell_h(q)$ is nondecreasing in each parameter. See \cite{MOT} for an alternative definition in terms of nested partitions.
The higher-order Bell numbers satisfy
\begin{equation}\label{eq:bell-transform}
\Bell_h(q)=\sum_{\pi\in\Pi([q])}
\prod_{A\in\pi}\Bell_{h-1}(|A|),
\end{equation}
where $\Pi([q])$ denotes the set of set partitions of $[q]$; this recurrence can be used as an alternative definition. 
Bell numbers also satisfy the following formula
\[
 \Bell_h(q+1)=\sum_{j=0}^{q}\binom qj
 \Bell_{h-1}(j+1)\Bell_h(q-j),
\]
which can be used to compute $\Bell_h(q)$ in polynomial time.
We use two estimates for Bell numbers.  There is an absolute constant
$C_{\mathrm{Bell}}$ such that
\begin{equation}\label{eq:bell-upper}
 \Bell_h(q)^{1/q}\leq C_{\mathrm{Bell}}\,q(h+1)^{1-1/q}
 \qquad(q\geq1,h\geq0).
\end{equation}
Moreover,
\[
 \Bell_h(q)^{1/q}=\Theta\bigl(qh^{1-1/q}\bigr)
 \qquad\text{whenever }q\geq2\text{ and }h\geq2\log^*q,
\]
with absolute implicit constants.  These facts follow from the analyses
of Makarychev, Ovsiankin, and Tani and Carlson, Makarychev, and
Mosenzon~\cite{MOT,CMM}; those works contain more detailed estimates in
the remaining parameter ranges.  Our exact guarantees use the Bell
numbers themselves, so the algorithm does not require an asymptotic
approximation to them.

\subsection{Log-convex sequences and perspectives}
\label{sec:prelim-perspectives}

In the relaxation below, we impose inequalities of the form
\[
 z_q^2\leq z_{q-1}z_{q+1}.
\]
They allow us to replace a product of several moment variables by one
variable of the combined order.  The following lemma states the form
needed in the rounding analysis.  It is a simpler analogue of the
pseudo-expectation majorization inequality of Makarychev, Ovsiankin, and
Tani~\cite[Lemma~22]{MOT}.  Its proof is in
Appendix~\ref{app:sequence-majorization}.

\begin{lemma}[Moment majorization]\label{lem:sequence-majorization}
Let $z_0,z_1,\ldots,z_R$ be nonnegative and satisfy
\[
 z_q^2\leq z_{q-1}z_{q+1}
 \qquad(1\leq q<R).
\]
Then, for positive integers $a_1,\ldots,a_d$ with
$a_1+\cdots+a_d\leq R$,
\begin{equation}\label{eq:sequence-majorization}
 \prod_{j=1}^d z_{a_j}
 \leq z_0^{d-1}z_{a_1+\cdots+a_d}.
\end{equation}
\end{lemma}

\begin{lemma}[Interpolation between moments]\label{lem:moment-interpolation}
Let $X$ be a nonnegative random variable and let $0\leq a<b<c$.  Then
\begin{equation}\label{eq:moment-interpolation}
 \E[X^b]
 \leq
 \E[X^a]^{(c-b)/(c-a)}
 \E[X^c]^{(b-a)/(c-a)}.
\end{equation}
\end{lemma}

\begin{proof}
Put $\lambda=(b-a)/(c-a)$.  Then
$X^b=(X^a)^{1-\lambda}(X^c)^\lambda$.  H\"older's inequality with
conjugate exponents $1/(1-\lambda)$ and $1/\lambda$ proves
\eqref{eq:moment-interpolation}.
\end{proof}

For $s>1$, the perspective of the convex function $u\mapsto u^s$ at
$(w,y)$ is $y(w/y)^s$ for $y>0$; this is a standard construction that
preserves convexity~\cite[Section~3.2.6]{Boyd}.  We denote its closed
extension to nonnegative $w$ and $y$ by
\begin{equation}\label{eq:perspective}
 \operatorname{persp}_s(w,y)=
 \begin{cases}
  w^s/y^{s-1},&y>0,\\
  0,&(w,y)=(0,0),\\
 +\infty,&y=0,\ w>0.
 \end{cases}
\end{equation}
Thus $\operatorname{persp}_s$ is convex.  Recall that a
second-order-cone constraint is an inequality of the form
$\lVert Ax+b\rVert_2\leq c^\top x+d$; every such constraint defines a
convex set.  For nonnegative $z_{q-1},z_q,z_{q+1}$, the inequality
$z_q^2\leq z_{q-1}z_{q+1}$ is equivalent to
\[
\bigl\lVert(2z_q,z_{q-1}-z_{q+1})\bigr\rVert_2
\leq z_{q-1}+z_{q+1}.
\]
Thus the log-convexity inequalities used below are second-order-cone
constraints.  Together, these observations imply convexity of the
feasible region and of the objectives used below.

\section{The Relaxation and the Integer Case}
\label{sec:relaxation-rounding}

In this section, we define the convex program for series-parallel graphs, describe the rounding procedure,
and prove the moment bound that drives both the integer and the
non-integral analyses.  

\subsection{The convex moment relaxation}
\label{sec:moment-relaxation}
Our convex relaxation strengthens the basic natural flow relaxation 
for the problem. In the basic flow relaxation, we have a non-negative variable $p_e$ for every edge of the graph. We require that the variables $p_e$ define a unit $s$-$t$ flow. The objective is to minimize $\|\sum_e p_e c(e)\|_p$. This is a valid relaxation, since every $s$-$t$ path $P$ defines a corresponding integral solution that routes the unit flow along $P$.  However, as is, this relaxation provides only a trivial approximation. Below, we show how to strengthen this relaxation.

Before we describe the new ingredients, we formulate the basic relaxation somewhat differently, using the fact that we deal with series-parallel graphs. We introduce a variable $p_B$ for every block of the graph. The variable represents the amount of flow entering block $B$ or equivalently the probability that the path visits $B$.
If a block $B_e$ consists of a single edge, we write $p_e=p_{B_e}$ for brevity (this is consistent with our previous notation).

We have the following basic constraints
for every block $B$ and its child blocks $B_1,\ldots,B_d$
\begin{align}
 p_G &= 1,\label{eq:p-root}\\
 p_{B_j} &= p_B
 &&\text{if $B$ is a series block and $j\in[d]$},\label{eq:p-series}\\
 \sum_{j=1}^d p_{B_j} &= p_B
 &&\text{if $B$ is a parallel block}.\label{eq:p-parallel}\\
 p_B&\geq 0
\end{align}

Fix an integer $Q\geq1$.  Eventually, $Q=\lfloor p\rfloor$ for
non-integral $p$, while $Q=p$ for integral $p$. For every block $B$, coordinate $i\in[\ell]$, and $q\in[Q]$, introduce a nonnegative variable $w_{B,i,q}$, which we will refer to as a moment variable. We also set
\begin{equation}\label{eq:w-zero}
 w_{B,i,0}=p_B.
\end{equation}
To explain the intended meaning of these variables, consider a
distribution over $s$--$t$ paths and let $P$ denote a path drawn from
this distribution. Consider the cost of $P_B$ (the segment of $P$ within $B$) with respect to $c_i$; it is 0 if $P$ does not visit $B$. Then $w_{B,i,q}$ is the $q$-th moment of this cost. More formally, let $A_B$ be the event that $P$ visits $B$.  The
intended value of $p_B$ is $\Prb(A_B)$, and the corresponding value of
$w_{B,i,q}$ is
\[
 \E\!\left[\one[A_B]C_i(P,B)^q\right]
 =p_B\,\E\!\left[C_i(P,B)^q\mid A_B\right]
 \qquad (p_B>0).
\]
The relaxation does not require or ensure that the $w$-variables are the actual
moments of any distribution over paths; instead it ensures that $w_{B,i,q}$ satisfy only some specific constraints needed in the analysis that actual moments satisfy.  From the Cauchy--Schwarz inequality, we get that the actual moments satisfy the following log-convexity constraint:
\[
 \E\!\left[\one[A_B]C_i(P,B)^q\right]^2
 \leq
 \E\!\left[\one[A_B]C_i(P,B)^{q-1}\right]
 \E\!\left[\one[A_B]C_i(P,B)^{q+1}\right]
 \qquad(1\leq q<Q).
\]
When $q=1$, the term of order zero is $\one[A_B]$, in agreement
with~\eqref{eq:w-zero}.
This justifies the following constraints that we add to our relaxation
\begin{align}
 w_{B_e,i,q}&=p_e c_i(e)^q
 &&(e\in E,\ i\in[\ell],\ q\in[Q]),\label{eq:w-leaf}\\
 w_{B,i,q}&\geq \sum_{j=1}^d w_{B_j,i,q}
 &&(B\text{ internal},\ i\in[\ell],\ q\in[Q]),\label{eq:w-additive}\\
 w_{B,i,q}^2&\leq w_{B,i,q-1}w_{B,i,q+1}
 &&(B\in\cT,\ i\in[\ell],\ 1\leq q<Q).
 \label{eq:w-log-convex}
\end{align}
For brevity, define
$U_{B,i}=\sum_{e\in E(B)}c_i(e)$, where the quantities $U_{B,i}$ are determined by the input and are not relaxation variables, and add the valid linear bounds
\begin{equation}\label{eq:w-upper}
0\leq w_{B,i,q}\leq p_B U_{B,i}^q.
\end{equation}
The following lemma verifies that every path $P$ defines a feasible solution to our relaxation.

\begin{lemma}[Variables associated with a path]\label{lem:path-embedding}
Every $s$--$t$ path $P$ gives a feasible solution for the convex program
\eqref{eq:p-root}--\eqref{eq:w-upper} given by
\[
 p_B=\one[P\text{ visits }B],
 \qquad
 w_{B,i,q}=p_B\,C_i(P,B)^q.
\]
\end{lemma}

\begin{proof}
Variables $p_B$ satisfy~\eqref{eq:p-root}--\eqref{eq:p-parallel}.
For an edge $e$, the definition gives
$w_{B_e,i,q}=p_ec_i(e)^q$.  Also
$C_i(P,B)\leq U_{B,i}$ whenever $P$ visits $B$, which proves
\eqref{eq:w-upper}. We verify~\eqref{eq:w-additive}. At a parallel node $B$, only one child block $B_j$ is visited and thus the constraint trivially holds. At
a series node $B$ with child blocks $B_1,\ldots,B_d$,
\[
C_i(P,B)^q =  
 \left(\sum_{j=1}^d C_i(P, B_j)\right)^q\geq\sum_{j=1}^d C_i(P, B_j)^q.
\]
Finally, every log-convexity constraint~\eqref{eq:w-log-convex} becomes an equality.
\end{proof}

Lemma~\ref{lem:path-embedding} shows that there is a feasible solution corresponding to every $s$--$t$ path.  This is the precise sense
in which it is a relaxation of the path problem.  The feasible region
is also convex: all its constraints are linear except
for~\eqref{eq:w-log-convex}, which is a second-order-cone constraint by
the equivalent formulation in Section~\ref{sec:prelim-perspectives}.
It is compact as well.  Indeed, the visitation constraints imply
$0\leq p_B\leq1$, and~\eqref{eq:w-upper} then bounds every moment
variable.  The formulation has $O(\ell\cdot |\cT|\cdot Q)$ variables and constraints.

We emphasize a distinction that will matter for non-integral $p$.  When
$p$ is an integer and $Q=p$, the objective $\sum_i w_{G,i,p}$ equals
$\lVert\cost(P)\rVert_p^p$ on the assignment associated with a path
$P$.  Thus, for integer $p$, this is an objective-preserving relaxation
in the usual sense.  For non-integral $p$, the objectives introduced in
Section~\ref{sec:convex-objective} contain additional local penalties
and need not equal $\lVert\cost(P)\rVert_p^p$ on a path $P$.  Instead,
they are
designed to satisfy the two inequalities needed by the algorithm:
Proposition~\ref{prop:rounding-domination} shows that they dominate the
expected $p$-th power of the cost produced by rounding, while
Proposition~\ref{prop:completeness} and~\eqref{eq:Lambda-below-two} show
that they remain small on an optimal path.  Accordingly, for
non-integral $p$, the term \emph{relaxation} refers to the feasible
region, not to an objective-preserving extension of the original
problem.

\subsection{Rounding and the integer-moment bound}\label{sec:rounding}

We use the edge probabilities to sample a path by a
random walk.  We then give an equivalent recursive description used in
the moment analysis.

For a vertex $u\neq t$, let $\delta^+(u)$ be the set of edges leaving
$u$ and let
\[
 p_u=\sum_{e\in\delta^+(u)}p_e.
\]
Let $p_t=1$, which is the amount of flow entering $t$.

\begin{definition}[Random-walk rounding]\label{alg:random-walk}
Start at $s$.  Whenever the walk is at a vertex $u\neq t$, choose an
outgoing edge $e$ with probability proportional to $p_e$; namely, choose
$e\in\delta^+(u)$ with probability
\[
 \frac{p_e}{\sum_{f\in\delta^+(u)}p_f}=\frac{p_e}{p_u}.
\]
Use fresh randomness at every step.  Stop when we reach $t$ and return
the resulting path $P$.
\end{definition}

We note that the walk traverses every edge $e$ with probability exactly
$p_e$ and visits every vertex $u$ with probability exactly $p_u$:
\[
 \Prb(e\in P)=p_e
 \quad(e\in E),
 \qquad
 \Prb(u\in P)=p_u
 \quad(u\in V).
\]
Here is the flow-conservation proof, also used by Makarychev,
Ovsiankin, and Tani~\cite[Lemma~24]{MOT}.  Process the vertices in
topological order.  The walk visits $s$ with probability $1=p_s$, so
every edge $e$ leaving $s$ is traversed with probability
$p_e/p_s=p_e$.  Now suppose that the edge claim is known for all edges
entering a vertex $u\neq s$.  Since the graph is acyclic, the events of
entering $u$ along these edges are disjoint.  Their probabilities sum to
$p_u$ by flow conservation when $u\neq t$, and to $1=p_t$ when $u=t$.
Thus the vertex claim holds.  If $u\neq t$ and $p_u=0$, the vertex is
never reached and every edge leaving it has probability zero.  If
$u\neq t$ and $p_u>0$, every edge $e$ leaving $u$ is traversed with probability
$p_u(p_e/p_u)=p_e$.  This completes the induction.  It also shows that
the transition probability is well defined at every vertex reached by
the walk and that the walk reaches $t$ with probability one.

For the analysis, it is convenient to give an equivalent recursive
definition of the algorithm.

\begin{definition}[Equivalent recursive description]\label{alg:rounding}
Conditional on the random walk visiting a block $B$ with $p_B>0$,
$\operatorname{Round}(B)$ generates the path used to travel from the
source $s_B$ to the sink $t_B$ of $B$.  It is defined recursively as
follows.
\begin{enumerate}
 \item If $B$ is a leaf edge $e$, return $e$.
 \item If $B$ is parallel with children $B_1,\ldots,B_d$, choose $B_j$
 with probability $p_{B_j}/p_B$ and return $\operatorname{Round}(B_j)$.
 \item If $B$ is series with children $B_1,\ldots,B_d$, independently
 compute $P_j=\operatorname{Round}(B_j)$ for every $j\in[d]$ and return
 their concatenation $P_1\circ\cdots\circ P_d$.
\end{enumerate}
\end{definition}

An induction on the decomposition shows that $\operatorname{Round}(G)$
from Definition~\ref{alg:rounding} and the random walk in
Definition~\ref{alg:random-walk} have the same distribution.  At a
parallel block, child $B_j$ carries a $p_{B_j}/p_B$ fraction of the flow
through the block.  Conditional on visiting a series block, the walk
traverses every child, and its choices in the different children are
independent.  The same induction shows that the probability of visiting
any block $B$ is $p_B$.

For $p_B>0$, write
\[
 v_{B,i,q}=\frac{w_{B,i,q}}{p_B},
 \qquad v_{B,i,0}=1.
\]

\begin{lemma}[Bell moment bound]\label{lem:bell-moment}
Let $P$ be produced by the random-walk rounding in
Definition~\ref{alg:random-walk}.  If $B$ has order
$h$ and $p_B>0$, then for every $i\in[\ell]$ and integer
$q\in\{0,1,\ldots,Q\}$,
\begin{equation}\label{eq:conditional-bell}
 \E[C_i(B)^q\mid P\text{ visits }B]
 \leq \Bell_h(q)v_{B,i,q}.
\end{equation}
Consequently, for every $q\in[Q]$,
\begin{equation}\label{eq:unconditional-bell}
 \E[C_i(B)^q]\leq \Bell_h(q)w_{B,i,q}.
\end{equation}
\end{lemma}

\begin{proof}
The proof is by induction on the depth of the series-parallel decomposition.  For $q=0$, both sides of
\eqref{eq:conditional-bell} equal one.  Hence assume $q\geq1$.  For a block $B$ consisting of a single edge
$e$, conditional on
visiting the edge, both $C_i(B)^q$ and $v_{B,i,q}$ equal $c_i(e)^q$.

Now we assume that $B$ is a composite block obtained by composing its children.
Suppose first that $B$ is parallel, with children
$B_1,\ldots,B_d$.  Children with $p_{B_j}=0$ may be omitted.
Applying the induction hypothesis to child blocks and using~\eqref{eq:w-additive}, we obtain
\[
 \E[C_i(B)^q\mid P\text{ visits }B]
 \leq \sum_{j=1}^d\frac{p_{B_j}}{p_B}
       \Bell_h(q)\frac{w_{B_j,i,q}}{p_{B_j}}
 \leq \Bell_h(q)v_{B,i,q}.
\]

Now let $B$ be a series composition of
$B_1,\ldots,B_d$.  Let $\mathcal{E}$ be the event that $P$ visits $B$.
Importantly, if $\mathcal E$ happens, then $P$ visits all $B_1, \dots, B_d$; for every $j$, if $P$ visits $B_j$, then $\mathcal{E}$ happens.

Define
$X_j=C_i(B_j)$.  The random variables $X_j$ are mutually independent given $\mathcal{E}$ and thus
\[
\E\left[\left(\sum_{j=1}^d X_j\right)^q\given\mathcal{E}\right]
 =\sum_{\sigma:[q]\to[d]}
   \prod_{j:\,\sigma^{-1}(j)\neq\varnothing}
   \E\left[X_j^{|\sigma^{-1}(j)|}\given\mathcal{E}\right].
\]
Using the induction hypothesis, we obtain upper bounds for all terms 
$\E\left[X_j^{|\sigma^{-1}(j)|}\given\mathcal{E}\right]$:
\[
\E\left[X_j^{|\sigma^{-1}(j)|}\given\mathcal{E}\right]
=
\E\left[X_j^{|\sigma^{-1}(j)|}\given P\text{ visits } B_j\right]
\leq 
\Bell_{h-1}\left(|\sigma^{-1}(j)|\right)v_{B_{j},i,|\sigma^{-1}(j)|}.
\]

Note that the nonempty subsets $\sigma^{-1}(j)\subseteq [q]$ form a partition $\pi$ of $[q]$. Fix a partition $\pi$ of $[q]$ with at most $d$ parts. If $\sigma$ defines the partition $\pi$, then $\sigma$ is a constant on every $A\in \pi$. Slightly abusing notation, we will denote the value of $\sigma$ on $A$ by $\sigma(A)$.
Consider the sum over all $\sigma$ that define the partition $\pi$.
\[
\sum_{\sigma}
 \prod_{A\in\pi}
\E\left[X_{\sigma(A)}^{|A|}\given\mathcal{E}\right]
 \leq
 \left(\prod_{A\in\pi}\Bell_{h-1}(|A|)\right)
 \sum_{\sigma}\prod_{A\in\pi}v_{B_{\sigma(A)},i,|A|}
 \leq
 \left(\prod_{A\in\pi}\Bell_{h-1}(|A|)\right)
 \prod_{A\in\pi}
 \sum_{j=1}^d v_{B_j,i,|A|}.
\]
Using~\eqref{eq:w-additive} and Lemma~\ref{lem:sequence-majorization},
we further obtain
\[
 \left(\prod_{A\in\pi}\Bell_{h-1}(|A|)\right)
 \prod_{A\in\pi}
 \sum_{j=1}^d v_{B_j,i,|A|}
 \leq
 \left(\prod_{A\in\pi}\Bell_{h-1}(|A|)\right)
 \prod_{A\in\pi}v_{B,i,|A|}
 \leq
 \left(\prod_{A\in\pi}\Bell_{h-1}(|A|)\right)v_{B,i,q}.
\]
The expansion above only applies to partitions $\pi$ with at most $d$ parts. Summing the resulting bound over such $\pi$, and extending the sum to all $\pi\in\Pi([q])$ (the set of all partitions of $[q]$) --- which only adds nonnegative terms --- then using recurrence~\eqref{eq:bell-transform} for Bell numbers proves~\eqref{eq:conditional-bell}, as required.
For $q\geq1$, multiplication by $p_B$ gives
\eqref{eq:unconditional-bell}; if $p_B=0$, both sides are zero by
\eqref{eq:w-upper}.  
\end{proof}

We can now prove the theorem for integer $p$.  For integer $p$, set $Q=p$ and
use the objective
\begin{equation}\label{eq:integer-objective}
 \sum_{i=1}^\ell w_{G,i,p}.
\end{equation}
The only remaining ingredient is that the convex program can be solved
to any prescribed relative accuracy in polynomial time.

\begin{lemma}[Approximate optimization, integer case]
\label{lem:optimization-integer}
Let $p$ be an integer and $Q=p$.  For every $\eta>0$, a feasible
solution of~\eqref{eq:p-root}--\eqref{eq:w-upper} whose
objective~\eqref{eq:integer-objective} is at most $(1+\eta)$ times the
optimum can be found in time polynomial in the encoded instance size,
$p$, and $1/\eta$.
\end{lemma}

The proof is a standard application of the ellipsoid method; we give it
in Appendix~\ref{app:optimization}, together with the analogous
statement for the objectives of Section~\ref{sec:nonintegral}.

\begin{proof}[Proof of Theorem~\ref{thm:integer}]
By Lemma~\ref{lem:path-embedding}, the variables associated with an
optimal path have objective $\OPT_p^p$.  Let
$F_p=\sum_iw_{G,i,p}$ be the objective of the solution found by
Lemma~\ref{lem:optimization-integer}, so
$F_p\leq(1+\eta)\OPT_p^p$.  By Lemma~\ref{lem:bell-moment}, rounding
this solution gives
\[
 \E\norm{\cost(P)}_p^p
 =\sum_{i=1}^\ell\E[C_i(G)^p]
 \leq \Bell_k(p)F_p
 \leq(1+\eta)\Bell_k(p)\OPT_p^p.
\]
By Jensen's inequality,
\[
 \E\norm{\cost(P)}_p
 \leq\left(\E\norm{\cost(P)}_p^p\right)^{1/p}
 \leq(1+\eta)^{1/p}\Bell_k(p)^{1/p}\OPT_p.
\]
Taking $\eta=(1+\varepsilon)^p-1$ proves the theorem.  To obtain a
high-probability guarantee, we can simply sample many independent paths
and return the cheapest.
\end{proof}

\section{Non-Integral \texorpdfstring{$p$}{p}}
\label{sec:nonintegral}

In this section, we analyze the case of non-integral $p>1$. 
We first extend the two-summand power inequality
\eqref{eq:two-summand} to an arbitrary number of summands and derive
the fractional-moment bounds \eqref{eq:sum-below-two} and
\eqref{eq:sum-above-two}.  These inequalities are the main tools used
throughout the section.

We then define convex objectives for non-integral $p$, separately for
$p>2$ and $1<p<2$.  As before, every path $P$ gives a feasible solution
to the convex program.  Unlike in the integer case, however, the value
of the new objective on this solution need not equal
$\lVert\cost(P)\rVert_p^p$, because the objective contains additional
terms associated with series blocks.  We show that its value is at most
a controlled factor times $\lVert\cost(P)\rVert_p^p$, while it
upper-bounds the expected $p$-th power of the cost produced by rounding.
After estimating the resulting factors, Section~\ref{sec:algorithm}
combines approximate optimization with random-walk rounding to complete
the analysis of the algorithm.

Let $Q=\lfloor p\rfloor$.  Note that $p/q>1$ for every $q\in[Q]$.

\subsection{Fractional-moment inequalities}\label{sec:fractional}

The two-summand inequality~\eqref{eq:two-summand} controls the $p$-th
power of the sum of two nonnegative terms.  At a series block $B$ with
children $B_1,\ldots,B_d$, however, the cost accumulated in coordinate
$i$ is the sum of the corresponding costs in its children:
\[
 C_i(B)=\sum_{j=1}^d C_i(B_j).
\]
Since the number of children need not be bounded, we extend
\eqref{eq:two-summand} to an arbitrary number of summands while keeping
the constant independent of $d$.  We then use the conditional independence
of the rounded child costs, given that the series block is visited, to derive
the fractional-moment bounds needed below.

\begin{lemma}[Multi-summand power inequality]\label{lem:multi-summand}
Let $x_1,\ldots,x_d\geq0$ and $S=\sum_{j=1}^d x_j$.  Then
\begin{equation}\label{eq:multi-summand}
 S^p\leq\sum_{j=1}^d x_j^p+C_p
 \sum_{j=1}^d x_j(S-x_j)^{p-1},
\end{equation}
where $C_p=1$ for $1<p<2$ and $C_p=K_p$ for $p\geq2$.
\end{lemma}

\begin{proof}
Suppose first that $1<p<2$ and put $\alpha=p-1\in(0,1)$.  The
subadditivity of $z\mapsto z^\alpha$ gives
\[
 S^\alpha-x_j^\alpha\leq(S-x_j)^\alpha.
\]
Since $S^p=\sum_jx_jS^{p-1}$, multiplication by $x_j$ and summation
prove~\eqref{eq:multi-summand} with constant one.

For $p\geq2$, induct on $d$.  For $d=1$ the two sides are equal, and the case
$d=2$ is the two-summand inequality proved in
Appendix~\ref{app:scalar-inequality}.  Put
$T=\sum_{j<d}x_j$ and apply that inequality to $T+x_d$, followed by the
induction hypothesis for $T$.  For every $j<d$, superadditivity of
$z^{p-1}$ gives
\[
 (S-x_j)^{p-1}
 =((T-x_j)+x_d)^{p-1}
 \geq(T-x_j)^{p-1}+x_d^{p-1}.
\]
Thus the terms indexed by $j<d$ on the right of
\eqref{eq:multi-summand} absorb both the old induction terms and
$x_d^{p-1}T$; the term indexed by $d$ is
$x_d T^{p-1}$.  This proves the induction step with the same constant
$K_p$.
\end{proof}

The following probabilistic form is the only fractional-moment estimate
needed by the algorithm.

\begin{lemma}[Fractional moment of an independent sum]
\label{lem:fractional-sum}
Let $X_1,\ldots,X_d$ be independent nonnegative random variables, let
$S=\sum_j X_j$, and write $M(q)=\E[S^q]$.
\begin{enumerate}
 \item If $1<p<2$, then
 \begin{equation}\label{eq:sum-below-two}
  \E[S^p]\leq\sum_{j=1}^d\E[X_j^p]+M(1)^p.
 \end{equation}
 \item If $p>2$ is non-integral and $p=r+\delta$ as in
 \eqref{eq:def-D}, then
 \begin{equation}\label{eq:sum-above-two}
  \E[S^p]\leq\sum_{j=1}^d\E[X_j^p]
  +K_p M(r-1)^{1-\delta}M(r)^\delta M(1).
 \end{equation}
\end{enumerate}
\end{lemma}

\begin{proof}
Let $Y_j=S-X_j$ and $\mu_j=\E X_j$, so $X_j$ and $Y_j$ are
independent.  For $1<p<2$, Lemma~\ref{lem:multi-summand}, independence,
and Jensen's inequality give
\begin{align*}
 \E[S^p]-\sum_j\E[X_j^p]
 &\leq\sum_j\mu_j\E[Y_j^{p-1}]\\
 &\leq\sum_j\mu_j\bigl(\E Y_j\bigr)^{p-1}
 \leq\left(\sum_j\mu_j\right)^p=M(1)^p.
\end{align*}

Now let $p>2$.  Apply Lemma~\ref{lem:moment-interpolation} with
$(a,b,c)=(r-1,p-1,r)$, and then use the pointwise bound $Y_j\leq S$:
\[
 \E[Y_j^{p-1}]
 \leq \E[Y_j^{r-1}]^{1-\delta}\E[Y_j^r]^\delta
 \leq M(r-1)^{1-\delta}M(r)^\delta.
\]
Apply Lemma~\ref{lem:multi-summand}, use independence, and sum
$\sum_j\mu_j=M(1)$ to obtain~\eqref{eq:sum-above-two}.
\end{proof}

For the range $p>2$, define
\begin{equation*}
 \lambda_- =\frac{(r-1)(1-\delta)}p,
 \qquad
 \lambda_+ =\frac{r\delta}p,
 \qquad
 \lambda_1=\frac1p.
\end{equation*}
These numbers are nonnegative and sum to one.  Weighted AM--GM gives,
for all $u_-,u_+,v_1\geq0$,
\begin{equation}\label{eq:weighted-young}
 u_-^{1-\delta}u_+^\delta v_1
 \leq
 \lambda_-u_-^{p/(r-1)}
 +\lambda_+u_+^{p/r}
 +\lambda_1v_1^p.
\end{equation}

\subsection{The objective for \texorpdfstring{$p>2$}{p > 2}}
\label{sec:convex-objective}

For $q\in[Q]$, define the convex quantity
\begin{equation*}
 \Psi_{B,i,q}
 =\operatorname{persp}_{p/q}(w_{B,i,q},p_B)
 =\frac{w_{B,i,q}^{p/q}}{p_B^{p/q-1}},
\end{equation*}
with the closed interpretation~\eqref{eq:perspective} when $p_B=0$.
Set $Q=r$.  If a series block $B$ has order $h$, define
\begin{equation}\label{eq:local-objective}
 L_{B,i}=K_pD_h(p)
 \left(
  \lambda_-\Psi_{B,i,r-1}
  +\lambda_+\Psi_{B,i,r}
  +\lambda_1\Psi_{B,i,1}
 \right).
\end{equation}
Denote the vector of all variables $p_B$ by $\mathbf p$.
The convex program minimizes
\begin{equation*}
 \Phi_p(\mathbf p,w)=
 \sum_{i=1}^\ell
 \left(
  \sum_{e\in E}p_e c_i(e)^p
  +\sum_{B\in\cS}L_{B,i}
 \right)
\end{equation*}
subject to~\eqref{eq:p-root}--\eqref{eq:w-upper}.

\begin{proposition}[Rounding domination]\label{prop:rounding-domination}
For every feasible solution, the random-walk rounding in
Definition~\ref{alg:random-walk} produces a path $P$ satisfying
\begin{equation}\label{eq:rounding-domination}
 \E\norm{\cost(P)}_p^p\leq\Phi_p(\mathbf p,w).
\end{equation}
\end{proposition}

\begin{proof}
Fix a coordinate $i$ and a visited series block $B$ of order $h$, with
children $B_1,\ldots,B_d$.  Conditional on visiting $B$, let
$X_j=C_i(B_j)$, $S=\sum_jX_j$, and
$M(q)=\E[S^q\mid P\text{ visits }B]$.  The $X_j$ are
mutually independent.  Lemma~\ref{lem:bell-moment} gives
\[
 M(q)\leq \Bell_h(q)v_{B,i,q}
 \qquad(q\in\{1,r-1,r\}).
\]
The excess of $\E[S^p\mid P\text{ visits }B]$ over the sum of the child
$p$-th moments
is therefore, by~\eqref{eq:sum-above-two}, at most
\[
 K_pD_h(p)
 v_{B,i,r-1}^{1-\delta}v_{B,i,r}^{\delta}v_{B,i,1}.
\]
Apply~\eqref{eq:weighted-young} and multiply by $p_B$.  The result is
exactly $L_{B,i}$.

To make the resulting induction explicit, define
\[
 H_i(B)=
 \sum_{e\in E(B)}p_ec_i(e)^p
 +\sum_{\substack{D\in\cS:\ E(D)\subseteq E(B)}}L_{D,i}.
\]
We prove $\E[C_i(B)^p]\leq H_i(B)$ from the leaves upward.  At a leaf
$e$, the two sides are $p_ec_i(e)^p$.  If $B$ is parallel, its visitation
event is the disjoint union of the child visitation events, so both the
moment and $H_i(B)$ are the sums of their child quantities.  If $B$ is
series, the local bound just proved gives
\[
 \E[C_i(B)^p]
 \leq\sum_{j=1}^d\E[C_i(B_j)^p]+L_{B,i}
 \leq\sum_{j=1}^dH_i(B_j)+L_{B,i}=H_i(B).
\]
At the root, summing this inequality over coordinates proves
\eqref{eq:rounding-domination}.
\end{proof}

It remains to compare the objective with an optimal path.

\begin{lemma}[Charging by order]\label{lem:charging}
Let $a_1,\ldots,a_k\geq0$.  For a deterministic path $P$ and a block $B$
of order at most $h$, define
\[
 F_i(P,B)=
 \sum_{\substack{D\in\cS:\ E(D)\subseteq E(B),\\P\text{ visits }D}}
 a_{\ord(D)}C_i(P,D)^p.
\]
Then
\begin{equation*}
 F_i(P,B)\leq\left(\sum_{j=1}^h a_j\right)C_i(P,B)^p.
\end{equation*}
\end{lemma}

\begin{proof}
The proof is by induction on the depth of the decomposition.  At a parallel block, only one child is
visited.  Let a series block $B$ of order $h$ have children
$B_1,\ldots,B_d$.  The block itself contributes $a_hC_i(P,B)^p$, while
the induction hypothesis bounds all descendants by
\[
 \left(\sum_{j=1}^{h-1}a_j\right)
 \sum_{y=1}^d C_i(P,B_y)^p
 \leq
 \left(\sum_{j=1}^{h-1}a_j\right)C_i(P,B)^p.
\]
This proves the claim.
\end{proof}

\begin{proposition}[Completeness]\label{prop:completeness}
Let
\begin{equation*}
 \Lambda_{k,p}=1+K_p\sum_{h=1}^{k}D_h(p).
\end{equation*}
The variables associated with every path $P$ by
Lemma~\ref{lem:path-embedding} satisfy
\begin{equation*}
 \Phi_p(\mathbf p,w)\leq\Lambda_{k,p}\norm{\cost(P)}_p^p.
\end{equation*}
\end{proposition}

\begin{proof}
For a visited series block $B$ of order $h$, every perspective in
\eqref{eq:local-objective} equals $C_i(P,B)^p$.  Since
$\lambda_-+\lambda_++\lambda_1=1$,
\[
 L_{B,i}=K_pD_h(p)C_i(P,B)^p.
\]
Apply Lemma~\ref{lem:charging} with $a_h=K_pD_h(p)$.  Finally,
$\sum_{e\in P}c_i(e)^p\leq C_i(P,G)^p$.  Summing over $i$ proves the
claim.
\end{proof}

\subsection{The objective for \texorpdfstring{$1<p<2$}{1 < p < 2}}
\label{sec:objective-below-two}

Here $Q=1$.  Minimize
\begin{equation*}
 \Phi_p(\mathbf p,w)=
 \sum_{i=1}^\ell\left(
  \sum_{e\in E}p_ec_i(e)^p
  +\sum_{B\in\cS}\Psi_{B,i,1}
 \right).
\end{equation*}
At a visited series block $B$ whose children are $B_1,\ldots,B_d$, Lemma~\ref{lem:fractional-sum} bounds the
excess $\E[C_i(B)^p] - \sum_{j=1}^d \E[C_i(B_j)^p]$ over the child moments by
\[
 p_B\E[C_i(B)\mid P\text{ visits }B]^p
 \leq p_Bv_{B,i,1}^p
 =\Psi_{B,i,1}.
\]
Here the inequality is Lemma~\ref{lem:bell-moment} for $q=1$, using
$\Bell_h(1)=1$.
The complete induction proving the corresponding bound is given next.
For a block $B$, let
\[
 H_i(B)=
 \sum_{e\in E(B)}p_ec_i(e)^p
 +\sum_{\substack{D\in\cS:\ E(D)\subseteq E(B)}}
   \Psi_{D,i,1}.
\]
We claim that $\E[C_i(B)^p]\leq H_i(B)$ for every block $B$.  At a leaf
the two sides are equal.  If $B$ is parallel, its visitation event is the
disjoint union of the child visitation events.  Therefore its moment is
the sum of the child moments, and the claim follows from the claims for
the children.  If $B$ is series with children $B_1,\ldots,B_d$, multiply
\eqref{eq:sum-below-two}, conditioned on visiting $B$, by $p_B$.  Since
$p_{B_j}=p_B$ for every child, this gives
\[
 \E[C_i(B)^p]
 \leq \sum_{j=1}^d\E[C_i(B_j)^p]+\Psi_{B,i,1}.
\]
The claims for the children now give $\E[C_i(B)^p]\leq H_i(B)$.  At the
root, summing this inequality over $i$ proves
$\E\norm{\cost(P)}_p^p\leq\Phi_p(\mathbf p,w)$.

For the variables associated with a deterministic path,
$\Psi_{B,i,1}=C_i(P,B)^p$ on every visited block and is zero otherwise.
Therefore the part of the objective belonging to coordinate $i$ is
\[
 \sum_{e\in P}c_i(e)^p
 +\sum_{\substack{B\in\cS:\ P\text{ visits }B}}C_i(P,B)^p.
\]
The first sum is at most $C_i(P,G)^p$, and
Lemma~\ref{lem:charging} with $a_h=1$ bounds the second by
$kC_i(P,G)^p$.  Thus
\begin{equation}\label{eq:Lambda-below-two}
 \Phi_p(\mathbf p,w)\leq(k+1)\norm{\cost(P)}_p^p.
\end{equation}

\subsection{Asymptotic form}

For $p>2$, we plug in upper bound~\eqref{eq:bell-upper} on Bell numbers into formula~\eqref{eq:def-D} for $D_h(p)$.  Since
\begin{align*}
 (r-1)(1-\delta)+r\delta&=p-1,\\
 (r-2)(1-\delta)+(r-1)\delta&=p-2,
\end{align*}
we obtain
\begin{equation*}
 D_h(p)\leq (C_{\mathrm{Bell}}\,p)^{p-1}(h+1)^{p-2}.
\end{equation*}
Consequently,
for $k\geq1$,
\begin{align*}
 \sum_{h=1}^kD_h(p)
 &\leq (C_{\mathrm{Bell}}\,p)^{p-1}k(2k)^{p-2}
 =2^{p-2}(C_{\mathrm{Bell}}\,p)^{p-1}k^{p-1},\\
 \Lambda_{k,p}^{1/p}
 &\leq O(p(k+1)^{1-1/p}).
\end{align*}
The implicit constant is absolute: $K_p^{1/p}<2$,
$2^{(p-2)/p}<2$, and $p^{1-1/p}\leq p$.  The case $k=0$ has no series
blocks and loss one.  For $1<p<2$,
\eqref{eq:Lambda-below-two} gives $O((k+1)^{1/p})$.

\subsection{The final algorithm}\label{sec:algorithm}

We now complete the proof of Theorem~\ref{thm:main}.  As in the
integer case, the only remaining ingredient is that the convex program can
be solved to any prescribed relative accuracy in polynomial time.

\begin{lemma}[Approximate optimization, non-integral case]
\label{lem:optimization}
Let $p$ be non-integral and $Q=\lfloor p\rfloor$.  For every $\eta>0$,
a feasible solution of~\eqref{eq:p-root}--\eqref{eq:w-upper} whose
objective $\Phi_p$ is at most $(1+\eta)$ times the optimum can be found
in time polynomial in the encoded instance size, $\lceil p\rceil$, and
$1/\eta$.  Here $\Phi_p$ is the objective of Section~\ref{sec:convex-objective}
when $p>2$ and that of Section~\ref{sec:objective-below-two} when $1<p<2$.
\end{lemma}

The proof is given in Appendix~\ref{app:optimization}.

Let $\Phi^*$ be the optimum fractional objective and let
$F=\Phi_p(\mathbf p,w)\leq(1+\eta)\Phi^*$ be the value of the feasible solution
found.  Define
\[
 \Gamma_{k,p}=
 \begin{cases}
  k+1,&1<p<2,\\
  \Lambda_{k,p},&p>2.
 \end{cases}
\]
Proposition~\ref{prop:completeness} and
inequality~\eqref{eq:Lambda-below-two} give
$\Phi^*\leq\Gamma_{k,p}\OPT_p^p$.  The rounding bound therefore gives
\[
 \E\norm{\cost(P)}_p^p
 \leq F
 \leq(1+\eta)\Gamma_{k,p}\OPT_p^p.
\]
By Jensen's inequality,
\[
 \E\norm{\cost(P)}_p
 \leq\left(\E\norm{\cost(P)}_p^p\right)^{1/p}
 \leq(1+\eta)^{1/p}\Gamma_{k,p}^{1/p}\OPT_p.
\]
Choosing $\eta=(1+\varepsilon)^p-1$ proves
Theorem~\ref{thm:main}.  As in the integer case, a high-probability
guarantee follows by drawing independent paths and returning the
cheapest.

\section{Hardness for Non-Integral \texorpdfstring{$p>2$}{p > 2}}
\label{sec:hardness}

In this section, we prove Theorem~\ref{thm:hardness-sp} and
Corollary~\ref{cor:hardness-general}.  Both are obtained by adapting the
hardness construction of Carlson, Makarychev, and Mosenzon~\cite{CMM}
for integer exponents.  We use their series-parallel construction as a
black box and add an interpolation argument that transfers their
soundness guarantee at the integer $r=\lfloor p\rfloor$ to the
non-integral exponent $p$.  The result on arbitrary graphs then follows
by letting the order of the construction grow with the input, exactly
as in their integral hardness result.


\subsection{Hardness on series-parallel graphs}
\label{sec:hardness-sp}

We use the construction of Carlson, Makarychev, and Mosenzon~\cite{CMM}
for integer $q\geq2$ as a black box.  We need two properties of their
construction beyond the gap stated in their theorem: after a common
rescaling, every path-cost vector has $\ell_1$-norm equal to one, and
the size of the construction can be tracked as the order $k$ grows.
We state the required form of their theorem.

\begin{lemma}[\cite{CMM}]\label{lem:cmm-normalized-gap}
Fix integers $q\geq2$ and $k\geq1$ and a parameter $\eta\in(0,1)$.
There is a reduction from $3$-SAT to $\ell_q$-Shortest Path on
series-parallel graphs of order $k$ with the following properties.
Let $D$ be the dimension of the cost vectors and write
$x_P=\cost(P)$.  Every instance produced by the reduction satisfies
\begin{equation}\label{eq:cmm-l1-normalization}
 \norm{x_P}_1=1
 \qquad\text{for every $s$--$t$ path $P$},
\end{equation}
and:
\begin{enumerate}
 \item if the formula is satisfiable, some path $P^*$ satisfies
 \begin{equation}\label{eq:cmm-completeness}
  x_{P^*}=D^{-1}\one;
 \end{equation}
 \item if the formula is unsatisfiable, every path $P$ satisfies
 \begin{equation}\label{eq:cmm-soundness}
  \norm{x_P}_q^q
  \geq (1-\eta)\Bell_k(q)D^{1-q}.
 \end{equation}
\end{enumerate}
For fixed $q$, $k$, and $\eta$, the reduction runs in polynomial time.
Moreover, there is an absolute constant $A_0$ such that, for
$\eta=1/2$, every $q\geq2$, every $k\geq q$, and every formula of size
$N\geq2$, the graph has at most
\begin{equation}\label{eq:cmm-graph-size}
 N^{A_0k\log(k+2)}
\end{equation}
vertices and edges, and the dimension $D$ and the time needed to write
the full list of edge costs are at most
\begin{equation}\label{eq:cmm-encoding-size}
 N^{A_0qk\log(k+2)}.
\end{equation}
\end{lemma}

\begin{proof}
The completeness and soundness statements are the reduction of
Carlson, Makarychev, and Mosenzon~\cite[Theorem~6.1]{CMM}, with their
parameters chosen so that the multiplicative loss is at most $\eta$,
followed by a common rescaling of all edge costs.

For completeness, we recall why the additional normalization
\eqref{eq:cmm-l1-normalization} holds.  In the base CMM instance, every
path has the same $\ell_1$-cost: in each hyperedge-coordinate block it
selects the same number of vectors, and every vector in their vector
system has the same $\ell_1$-mass.  This property is preserved by their
tensor product construction, since all entries are nonnegative and
\[
 \norm{u\otimes v}_1=\norm{u}_1\norm{v}_1.
\]
Thus every path in the final instance has a common $\ell_1$-cost;
divide all edge costs by this common value.  Under this normalization,
the completeness vector is the uniform vector $D^{-1}\one$, and the
CMM soundness guarantee becomes~\eqref{eq:cmm-soundness}.

The size bounds \eqref{eq:cmm-graph-size}
and~\eqref{eq:cmm-encoding-size} follow by tracking the parameters of
the construction in~\cite{CMM}.  Their reduction starts from a
Hypergraph Label Cover instance with hyperedges of arity $R$ and
soundness $\tau$, whose numbers of vertices, hyperedges, labels, and
colors are at most $N^{O(\log(R/\tau))}$; forms a base graph with one
parallel block per vertex and one group of coordinates per hyperedge,
of size polynomial in these quantities and in $R^{q}$; and then takes a
$k$-fold tensor power of the base graph, which raises the graph size and
the dimension to the $k$-th power.  The soundness factor satisfies
$\bigl(1-q/R\bigr)^{qk}(1-q^2\tau)^k\geq1-\eta$, so $\eta=1/2$ is
achieved with $R=\Theta(q^2k)$ and $\tau=\Theta(1/(q^2k))$.  For $k\geq q$
these give $\log(R/\tau)=O(\log(k+2))$, and substituting into the size
of the base graph and its $k$-th power gives
\eqref{eq:cmm-graph-size} and~\eqref{eq:cmm-encoding-size} for a single
absolute constant $A_0$.
\end{proof}

\begin{proof}[Proof of Theorem~\ref{thm:hardness-sp}]
Let $r$ and $\theta_{p,r}$ be as in the theorem.  Apply
Lemma~\ref{lem:cmm-normalized-gap} with $q=r$, where $\eta>0$ will be
chosen below.  For every nonnegative vector $x$, interpolation between
$\ell_1$, $\ell_r$, and $\ell_p$ gives
\begin{equation}\label{eq:hardness-norm-interpolation}
 \norm{x}_r
 \leq
 \norm{x}_1^{\frac{p-r}{r(p-1)}}
 \norm{x}_p^{\frac{p(r-1)}{r(p-1)}}.
\end{equation}
Consequently, if $x=x_P$ is the cost of a path in the unsatisfiable
case, then \eqref{eq:cmm-l1-normalization}, \eqref{eq:cmm-soundness},
and \eqref{eq:hardness-norm-interpolation} imply
\begin{align*}
 \norm{x_P}_p
 &\geq
 \norm{x_P}_r^{\frac{r(p-1)}{p(r-1)}} \\
 &\geq
 \bigl((1-\eta)\Bell_k(r)\bigr)^{\theta_{p,r}}
 D^{1/p-1}.
\end{align*}
On the other hand, the path in \eqref{eq:cmm-completeness} has
\[
 \norm{x_{P^*}}_p=D^{1/p-1}.
\]
Thus the common dimension factor cancels, and the gap for the
$\ell_p$ objective is
\[
 g_\eta=\bigl((1-\eta)\Bell_k(r)\bigr)^{\theta_{p,r}}.
\]
Choose $\eta>0$ sufficiently small that
\[
 g_\eta>\Bell_k(r)^{\theta_{p,r}}-\varepsilon.
\]
An approximation algorithm with the latter ratio would distinguish the
two cases by comparing its output with $g_\eta D^{1/p-1}$.  This
proves the claimed NP-hardness.

It remains only to interpret the factor asymptotically.  For fixed
$r$,
\[
 \Bell_k(r)=\Theta_r(k^{r-1})
 \qquad\text{\cite{Bell,SkauKristensen}},
\]
and hence
\[
 \Bell_k(r)^{\theta_{p,r}}
 =\Theta_p(k^{1-1/p}).
\]
For the uniform estimate, Carlson, Makarychev, and Mosenzon~\cite{CMM}
prove
\[
 \Bell_k(r)^{1/r}=\Omega\bigl(rk^{1-1/r}\bigr)
 \qquad\text{when }k\geq2\log^*r.
\]
Raising this bound to
\[
 \gamma_{p,r}=r\theta_{p,r}
 =\frac{r(p-1)}{p(r-1)}
\]
gives
\[
 \Bell_k(r)^{\theta_{p,r}}
 =\Omega\bigl(r^{\gamma_{p,r}}k^{1-1/p}\bigr).
\]
Since $r\leq p<r+1\leq3r/2$ and
\[
 \gamma_{p,r}-1=\frac{p-r}{p(r-1)}<\frac{1}{r(r-1)},
\]
we have $1\leq r^{\gamma_{p,r}-1}\leq r^{1/(r(r-1))}\leq\sqrt2$, and
hence $r^{\gamma_{p,r}}=\Theta(p)$ with universal constants.
Moreover, $k\geq2\log^*p$ implies $k\geq2\log^*r$.  Therefore the
hardness factor is
\[
 \Omega\bigl(p(k+1)^{1-1/p}\bigr)
\]
in the stated range, where we also used $k+1=\Theta(k)$ there.
\end{proof}

\subsection{Hardness on arbitrary graphs}
\label{sec:hardness-general}

Because series-parallel graphs are a subclass of arbitrary graphs,
Theorem~\ref{thm:hardness-sp} already implies that no constant-factor
approximation exists for any fixed non-integral $p>2$, unless
$\mathrm{P}=\mathrm{NP}$.  To prove Corollary~\ref{cor:hardness-general},
we let the order $k$ grow with the input and use the size bounds in
Lemma~\ref{lem:cmm-normalized-gap}.  The hard instances below have at
most $n^{O_p(1)}$ edges and coordinates, so their full explicit
representation is polynomial in $n$ for fixed $p$.

\begin{proof}[Proof of Corollary~\ref{cor:hardness-general}]
Let $r=\lfloor p\rfloor$.  The complexity assumption
implies that there is a constant $\delta_0>0$ for which $3$-SAT on
formulas of size $N$ cannot be solved in deterministic time
$2^{N^{\delta_0}}$.  Otherwise, polynomial reductions to $3$-SAT would
place all of NP in
$\bigcap_{\delta>0}\mathrm{DTIME}(2^{n^\delta})$.

Fix $a\in(0,\delta_0)$ and set $k=\lfloor N^a\rfloor$.  For all
sufficiently large $N$, we have $k\geq r$.  Apply
Lemma~\ref{lem:cmm-normalized-gap} with $q=r$ and $\eta=1/2$.  If
necessary, add isolated vertices, which do not create new $s$--$t$
paths, until the graph has
\[
 n=\left\lceil N^{A_0k\log(k+2)}\right\rceil
\]
vertices.  By~\eqref{eq:cmm-graph-size} its edges are at most $n$, up
to increasing $A_0$, and by~\eqref{eq:cmm-encoding-size} its dimension
and the time to write it down are $n^{O(r)}$.  Since $r$ is fixed, the
reduction and every algorithm polynomial in the full representation run
in time
\[
 2^{O_r(k\log k\log N)}
 =2^{O_r(N^a\log^2N)}
 <2^{N^{\delta_0}}
\]
for all sufficiently large $N$.

The definition of $n$ and $\log k=a\log N+O(1)$ give
\begin{equation}\label{eq:k-versus-n}
 \log n=\Theta(k\log k\log N),
 \qquad
 \log\log n=\Theta(\log k),
 \qquad
 k=\Theta_a\left(\frac{\log n}{\log^2\log n}\right).
\end{equation}
In the unsatisfiable case, every path cost $x_P$ satisfies
$\norm{x_P}_1=1$ and $\norm{x_P}_r^r\geq\tfrac12\Bell_k(r)D^{1-r}$ by
Lemma~\ref{lem:cmm-normalized-gap}.  The interpolation
\eqref{eq:hardness-norm-interpolation} therefore gives
$\norm{x_P}_p\geq(\tfrac12\Bell_k(r))^{\theta_{p,r}}D^{1/p-1}$, while
in the satisfiable case the path $P^*$ has
$\norm{x_{P^*}}_p=D^{1/p-1}$.  The ratio between the two is at least
\[
 \left(\tfrac12\Bell_k(r)\right)^{\theta_{p,r}}
 =2^{-\theta_{p,r}}
  \left(\Bell_k(r)^{1/r}\right)^{\gamma_{p,r}},
 \qquad
 \gamma_{p,r}=\frac{r(p-1)}{p(r-1)}.
\]
For large $N$, $k\geq2\log^*r$.  The uniform Bell lower bound used in
the proof of Theorem~\ref{thm:hardness-sp} and the identities
$r^{\gamma_{p,r}}=\Theta(p)$ and
$(1-1/r)\gamma_{p,r}=1-1/p$ show that this ratio is
\[
 \Omega\bigl(p k^{1-1/p}\bigr)
 =\Omega\left(
 p\left(\frac{\log n}{\log^2\log n}\right)^{1-1/p}
 \right),
\]
where the last equality uses~\eqref{eq:k-versus-n}.  Choose the constant
$c$ in Corollary~\ref{cor:hardness-general} smaller than the constant
implicit in this lower bound.  An algorithm with the stated ratio would
then distinguish satisfiable from unsatisfiable formulas within
$2^{N^{\delta_0}}$ time, a contradiction.  Before the harmless isolated
vertices are added, the hard graph is series-parallel; with or without
padding it is a valid arbitrary directed graph.
\end{proof}

\paragraph{AI use statement:}
The results in this paper, including the convex relaxation on which
the algorithm is based, are due to the authors and were proved without
the use of AI.  Large language models (ChatGPT~5.6 Sol and Claude
Fable~5.1) were used to check the proofs, to suggest minor
improvements, and in the drafting and editing of the text.  All
results, proofs, and text were reviewed and verified by the authors,
who take full responsibility for the content.

\bibliographystyle{plain}
\bibliography{references}

\appendix
\section{Proof of the moment-majorization lemma}
\label{app:sequence-majorization}

\begin{proof}[Proof of Lemma~\ref{lem:sequence-majorization}]
First assume that all entries are positive.  The ratios
$z_q/z_{q-1}$ are nondecreasing.  Hence, for $a,b\geq0$ with
$a+b\leq R$,
\[
 \frac{z_{a+b}}{z_a}
 =\prod_{j=1}^b\frac{z_{a+j}}{z_{a+j-1}}
 \geq
 \prod_{j=1}^b\frac{z_j}{z_{j-1}}
 =\frac{z_b}{z_0}.
\]
Iterating this inequality proves~\eqref{eq:sequence-majorization}.  For
the general case, replace every $z_q$ by $z_q+\xi$.  Log-convexity
implies
$2z_q\leq2\sqrt{z_{q-1}z_{q+1}}\leq z_{q-1}+z_{q+1}$, and hence
\[
 (z_q+\xi)^2
 \leq(z_{q-1}+\xi)(z_{q+1}+\xi).
\]
Thus the perturbed sequence is positive and log-convex.  Apply the
positive case and let $\xi$ decrease to zero.
\end{proof}

\section{The scalar power inequality}\label{app:scalar-inequality}

\begin{lemma}[Two-summand power inequality]\label{lem:two-summand}
For $a,b\geq0$ and $p>1$,
\begin{equation}\label{eq:two-summand}
 (a+b)^p\leq a^p+b^p+K_p
 \bigl(a^{p-1}b+b^{p-1}a\bigr),
\end{equation}
where $K_p$ is defined in~\eqref{eq:def-K}.
\end{lemma}

\begin{proof}
If $ab=0$, the two sides are equal.  Otherwise, homogeneity and symmetry
let us take $a=1$ and $t=b/a\in(0,1]$.  The least admissible constant is
\[
 \kappa_p(t)=
 \frac{(1+t)^p-1-t^p}{t+t^{p-1}}.
\]
Its endpoint values are
\[
 \kappa_p(1)=2^{p-1}-1,
 \qquad
 \lim_{t\downarrow0}\kappa_p(t)=
 \begin{cases}
  0,&1<p<2,\\
  1,&p=2,\\
  p,&p>2.
 \end{cases}
\]
It remains to locate the maximum.  Put $q=p-2$.  Integrating the mixed
derivative of $(u+v)^p$ over $[0,1]\times[0,t]$ gives
\[
 (1+t)^p-1-t^p
 =p(p-1)t I_q(t),
 \qquad
 I_q(t)=\int_0^1\!\int_0^1(u+tv)^q\,du\,dv.
\]
Since $t+t^{p-1}=t(1+t^q)$,
\begin{equation}\label{eq:kappa-integral}
 \kappa_p(t)=\frac{p(p-1)I_q(t)}{1+t^q}.
\end{equation}
Differentiation under the integral is valid for $q>-1$ and $t>0$.
After differentiating~\eqref{eq:kappa-integral}, combine the two terms
containing $t^{q-1}$ and interchange $u$ and $v$ in one copy of the
integral.  This yields
\begin{align}
 \kappa_p'(t)
  ={}&\frac{p(p-1)q}{(1+t^q)^2}
 \int_0^1\!\int_0^1 v\bigl(
   (u+tv)^{q-1}-(tv+t^2u)^{q-1}
 \bigr)\,du\,dv. \label{eq:kappa-derivative}
\end{align}
For $0<t<1$, we have $u+tv\geq tv+t^2u$.  The expression in
parentheses in~\eqref{eq:kappa-derivative} therefore has the sign of
$q-1$.  It follows that $\kappa_p'(t)$ has the sign of
$q(q-1)=(p-2)(p-3)$.  When $p=2$, formula
\eqref{eq:kappa-integral} gives $\kappa_p(t)=1$; when $p=3$, it gives
$\kappa_p(t)=3$.

Thus $\kappa_p$ is nondecreasing on $(0,1]$ for
$p\in(1,2)\cup(3,\infty)$ and nonincreasing for $p\in(2,3)$.  Its
maximum is the corresponding endpoint value listed above, which is
exactly~\eqref{eq:def-K}.  This proves~\eqref{eq:two-summand}.
\end{proof}

\section{Solving the convex program}\label{app:optimization}

\begin{proof}[Proof of Lemmas~\ref{lem:optimization-integer}
and~\ref{lem:optimization}]
The feasible set in the $(\mathbf p,w)$-variables is compact.  Its nonlinear constraints
$w_q^2\leq w_{q-1}w_{q+1}$ are standard rotated second-order-cone
constraints and can be separated in polynomial time.  To optimize a
perspective term, introduce a variable for its value.  The epigraph is
the set of triples $(w,y,t)$ satisfying
$t\geq\operatorname{persp}_s(w,y)$.  When $y>0$, the gradient of
$w^s/y^{s-1}$ gives a linear inequality that separates any point below
this set.  When $y=0$, constraint~\eqref{eq:w-upper} forces $w=0$, and
the condition is simply $t\geq0$.  Thus one can either verify each
constraint or produce a violated linear inequality in polynomial time.
We also impose $0\leq t\leq U_{B,i}^p$ on every such auxiliary variable.
This does not change the optimum:~\eqref{eq:w-upper} and $p_B\leq1$
give
\[
 \operatorname{persp}_{p/q}(w_{B,i,q},p_B)
 \leq p_BU_{B,i}^p\leq U_{B,i}^p.
\]
It does make the extended feasible set compact.  The standard
equivalence between separation and convex optimization~\cite{GLS}
allows the program to be solved to any prescribed additive accuracy.
For each exponent $s$ that occurs in the program, the corresponding
powers and gradients can be approximated to $b$ binary digits in time
polynomial in $b$ and in the encoding lengths of $s$ and the arguments.
Every exponent in the program is at most $p$, and the program has
$O(\ell|\cT|\lfloor p\rfloor)$ variables and constraints.  The
quantities $K_p$, $D_h(p)$, and $U_{B,i}^p$ can likewise be approximated
to the required precision in time polynomial in the encoded instance
size and $\lceil p\rceil$.

For completeness, we explain why the required relative accuracy also has
polynomial bit complexity.  A zero-cost path uses only edges whose entire
cost vector is zero, so it can be found by graph reachability.  Suppose no
such path exists, and let $L$ be the total binary encoding length of the
edge costs.  Every path of positive cost has norm at least $2^{-L}$.
For the fractional objectives, the rounding bounds proved in
Section~\ref{sec:nonintegral} imply
\[
 \Phi_p(\mathbf p,w)\geq \E\norm{\cost(P)}_p^p
 \geq\OPT_p^p\geq2^{-pL}
\]
for every feasible solution.  When $p$ is integral, the same argument
with Lemma~\ref{lem:bell-moment} gives
$\sum_iw_{G,i,p}\geq\OPT_p^p/\Bell_k(p)$.  More explicitly,
\eqref{eq:bell-upper} gives
\[
 \log \Bell_k(p)=O\bigl(p(\log p+\log(k+1))\bigr),
 \qquad
 \sum_iw_{G,i,p}\geq\frac{2^{-pL}}{\Bell_k(p)}.
\]
These inverse-exponential lower bounds let the ellipsoid method convert
polynomially accurate additive optimization into a relative $(1+\eta)$
guarantee.  The necessary precision, and hence the optimization time, is
polynomial in the encoded instance size, $\lceil p\rceil$, and the
requested accuracy; $p$ is not assumed to be fixed.
\end{proof}

\section{The reduction to series-parallel graphs}
\label{sec:general-reduction}

In this appendix, we prove Corollary~\ref{cor:general-graph}.  We first
state and prove a reduction used implicitly by Li, Xu, and
Zhang~\cite{LXZ} and then by Makarychev, Ovsiankin, and Tani~\cite{MOT}
in their algorithms for general graphs.

\begin{lemma}[Reduction to a series-parallel graph]
\label{lem:general-reduction}
Let $G=(V,E)$ be a directed graph with nonnegative vector edge costs.  For
every power of two $\rho$ and $a,b\in V$, one can construct a
series-parallel graph $G_{\rho,a,b}$ such that its terminal
paths map to $a$--$b$ walks in $G$ of at most $\rho$ hops with the same
cost, and every such walk comes from a terminal path with the same cost.
Moreover,
\[
 \ord(G_{\rho,a,b})\leq\log_2\rho
\]
and the size of $G_{\rho,a,b}$ is at most
$(|E|+|V|)(2|V|)^{O(\log\rho)}$.
\end{lemma}

\begin{proof}
Add a zero-cost stay arc $(v,v)$ for every $v\in V$.  It is enough to
represent walks of exactly $\rho$ steps in this augmented graph.  For
$\rho=1$, give $G_{1,a,b}$ fresh, distinct terminals and put between them
one parallel edge for every augmented arc from $a$ to $b$; the new edge
inherits the cost of that arc.  Thus $a$ and $b$ are state labels, and
the block terminals remain distinct even when $a=b$.  If there is no
such arc, regard the block as absent.

Let $\rho>1$.  For every $u\in V$ for which both recursive blocks exist,
take disjoint copies of $G_{\rho/2,a,u}$ and $G_{\rho/2,u,b}$, identify
the right terminal of the former with the left terminal of the latter at
a new junction $u'$, and compose the two blocks in series.  Take the
parallel composition of these series blocks over all $u$.  Dummy terminal
vertices and
zero-cost edges may be inserted solely to keep distinct copies disjoint;
they do not change any path cost.  This is a series-parallel graph.

A path chooses one middle vertex $u$ and then one path in each recursive
block, so induction gives an exact $\rho$-step augmented walk split after
$\rho/2$ steps.  Conversely every such walk determines its middle vertex
and two recursive paths.  Removing stay arcs gives a walk of at most
$\rho$ hops in $G$, without changing cost; any shorter walk can be padded
with stay arcs.

The base blocks have order zero.  Each recursion level introduces one
series composition, while the outer parallel composition does not
increase order, proving the order bound.  If $S(\rho)$ is the maximum
size of a block for a fixed pair of terminals, then
\[
 S(\rho)\leq2|V|S(\rho/2)+O(|V|),
\]
with $S(1)\leq |E|+|V|$.  Solving the recurrence gives the stated size
bound.
\end{proof}

For the general-graph result, we may assume that $p\leq\log\ell$.
Indeed, suppose that $p>\log\ell$ and $\ell\geq2$, and set
\[
 q=\max\{1,\lfloor\log\ell\rfloor\}.
\]
For every $z\in\R^\ell$,
\[
 \norm{z}_p\leq\norm{z}_q
 \leq\ell^{1/q-1/p}\norm{z}_p
 \leq4\norm{z}_p.
\]
The last inequality uses $q\geq(\log\ell)/2$.
Thus an approximation for the $\ell_q$ objective gives, with only a
constant-factor loss, an approximation for the $\ell_p$ objective.
Moreover, $q\leq p$ and $1-1/q\leq1-1/p$, so the bound obtained for $q$
is at most the bound stated in Corollary~\ref{cor:general-graph} for
$p$, up to a constant.  When $\ell=1$, ordinary shortest path is exact
for every $p$.

As discussed in the preliminaries, we may also assume that the graph is
simple, and hence that it has at most $n^2$ edges.  Let $L$ be the
maximum bit complexity of a scalar edge cost $c_i(e)$.  The total
encoding length is then at most
\[
 O(\ell n^2L)=\operatorname{poly}(\ell,n,L).
\]

\begin{proof}[Proof of Corollary~\ref{cor:general-graph}]
For $p=1$, ordinary shortest path solves the problem exactly, so assume
$p>1$.  By the norm comparison above, it is enough to consider
$p\leq\log\ell$; for a larger $p$, we run the algorithm with $q$ in
place of $p$.  An optimal path can be chosen simple because all cost
coordinates are nonnegative, so it has at most $n-1$ edges.  Choose
$\rho=2^{\lceil\log_2(n-1)\rceil}$ and construct
$\widehat G=G_{\rho,s,t}$.  Every path in $\widehat G$ maps to a walk in
$G$.  Deleting directed cycles coordinatewise decreases its cost and
produces an $s$--$t$ path.  Conversely, an optimal path in $G$ has a
corresponding path of the same cost in $\widehat G$.  Hence the two
instances have the same optimum.

Lemma~\ref{lem:general-reduction} gives a series-parallel decomposition
of order $k=\lceil\log_2(n-1)\rceil$ and quasi-polynomial size.  Apply
Theorem~\ref{thm:main} for non-integral $p$, or
Theorem~\ref{thm:integer} for integral $p$, and map the returned path
back to $G$.  Since $p\leq\log\ell$, all polynomial dependence on $p$
is absorbed by $\operatorname{poly}(\ell)$.  Together with the encoding
bound above, the running time is
$n^{O(\log n)}\operatorname{poly}(\ell,L,1/\varepsilon)$, which is
$n^{O(\log n)}$ times a polynomial in the input size and $1/\varepsilon$.
\end{proof}

\end{document}